\pdfoutput=1
\documentclass[aps,prl,reprint,superscriptaddress,longbibliography,amsmath,amssymb]{revtex4-2}

\usepackage{graphicx}
\usepackage{bm}
\usepackage[utf8]{inputenc}

\newcommand{\nh}{\mathbf{n}}
\newcommand{\nus}{\boldsymbol{\nu}}
\newcommand{\q}{\mathbf{q}}
\newcommand{\G}{\bm{\Gamma}}
\newcommand{\ds}{\Delta\sigma}
\newcommand{\ii}{\mathrm{i}}

\begin{document}

\title{Measuring the spin-splitter conductivity of altermagnets with light}

\author{Shun Zhou}
\email{zsphys@mail.jnmc.edu.cn}
\affiliation{School of Medical Information Engineering, Jining Medical University, Rizhao 276826, Shandong, China}
\affiliation{Robinson Research Institute, Victoria University of Wellington, Lower Hutt 5010, New Zealand}
\author{Fangwei Han}
\affiliation{School of Medical Information Engineering, Jining Medical University, Rizhao 276826, Shandong, China}
\author{Qi Zhang}
\affiliation{School of Medical Information Engineering, Jining Medical University, Rizhao 276826, Shandong, China}
\author{Shen V. Chong}
\email{shen.chong@vuw.ac.nz}
\affiliation{Robinson Research Institute, Victoria University of Wellington, Lower Hutt 5010, New Zealand}

\begin{abstract}
The spin-splitter conductivity of altermagnets, the conductivity difference between the two spins, eludes conventional magneto-optics. We show that without spin--orbit coupling, spin conservation ties the octupolar magneto-optical response exactly to this conductivity. First-principles calculations for CrSb, RuO$_2$, and KV$_2$Se$_2$O show that spin--orbit-activated orbital currents dominate in the visible, while near 0.8~eV the Kerr angles of C-type KV$_2$Se$_2$O(001) at oblique incidence, 0.8--1.8~$\mu$rad, measure this conductivity with surface corrections below 1\%.
\end{abstract}

\maketitle

Altermagnets are collinear magnets with compensated moments whose bands are spin split even without spin--orbit coupling (SOC), because a rotation or a mirror rather than a translation or inversion connects the two sublattices~\cite{Smejkal2022PRX,Smejkal2022PRXlandscape,Mazin2022PRX,Hayami2019JPSJ,Yuan2020PRB}. A property that makes them attractive for spintronics is the spin-splitter effect: an electric field drives different charge currents in the two spin channels, so that a charge current carries a spin current~\cite{Naka2019NatCommun,GonzalezHernandez2021PRL}. Its strength is set by the spin-splitter conductivity $\ds=\sigma_{\uparrow}-\sigma_{\downarrow}$, with spins quantized along the N\'eel vector. It was invoked to explain spin-torque experiments on RuO$_2$~\cite{Bose2022NatElectron,Bai2022PRL,Karube2022PRL}, whose magnetic order is itself debated~\cite{Berlijn2017PRL,Hiraishi2024PRL,Kessler2024npjSpintronics}. At finite frequency it also governs the optical spin conductivity~\cite{Hodt2026PRB} and underlies the spin polarization generated by linearly polarized light~\cite{Weber2024arXiv}. An optical measurement of $\ds$ would also test the debated stacking of KV$_2$Se$_2$O~\cite{Jiang2025NatPhys,Sun2025PRB,Thapa2026arXiv,Gu2026arXiv}.

Conventional magneto-optics measures the Hall conductivity at zero photon wave vector $\q$, which symmetry forbids for the N\'eel orientations of these materials~\cite{Smejkal2022NatRevMater} and strain can activate~\cite{Sun2025NanoLett}. Where it is allowed, as in MnTe and hematite, it reflects the Berry curvature and SOC rather than $\ds$~\cite{Rooj2026arXiv,Pan2025arXiv}, whereas the quantum metric gives a symmetric, Voigt-type optical anisotropy~\cite{Li2025arXiv,Rooj2026arXiv}. Magnetic multipoles beyond the dipole appear instead in the $\q$ dependence of the optical response~\cite{Krichevtsov1993JPCM,Tokura2018NatCommun,Graham1992PhilMag}, which first-principles methods treat at first order in $\q$, as for natural optical activity~\cite{Malashevich2010PRB,Zabalo2023PRL,Urru2025PRB}. The magnetic octupole of altermagnets~\cite{Sato2026npjQM,Martinelli2026PRR,Buiarelli2025PRB,Sato2025arXiv} gives a time-odd antisymmetric response at order $q^2$. \=Oik\'e \textit{et al.} predicted microradian Faraday rotation from it with tight-binding models that included only the coupling of the light's magnetic field to the spin and treated the signal as a bulk property in transmission at normal incidence~\cite{Oike2026arXiv}. Other optical probes of altermagnetic order include linear magnetobirefringence~\cite{Sunko2025arXiv}, photon drag~\cite{Ghorashi2026arXiv}, spin-resolved absorption~\cite{BagheriTagani2026arXiv}, and octupolar second-harmonic generation in CoF$_2$~\cite{Usachev2026PRL}.

Two questions remain open. The first is whether the octupolar response of real materials comes from the spin currents that define $\ds$ or from orbital currents activated by SOC. The second is whether a $\q$-independent surface Hall term, which symmetry allows wherever it allows the bulk octupolar term, masks the bulk response in a metal film thin enough to transmit light.

\begin{figure*}[t]
\includegraphics[width=\textwidth]{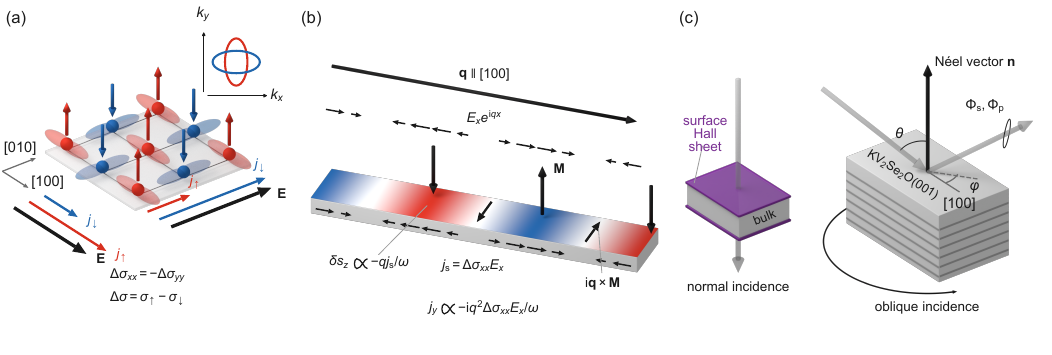}
\caption{\label{fig1}(a) Spin-splitter conductivity of a $d$-wave altermagnet with spin-up (red) and spin-down (blue) sublattices: an electric field $\mathbf{E}$ along [100] or [010] drives unequal currents $j_{\uparrow}$ and $j_{\downarrow}$, with $\ds_{xx}=-\ds_{yy}$. Inset: Fermi contours of the two spins, $k_x$ along [100]. (b) Snapshot for the in-plane components $q_x$ and $E_x$ of $p$ light: the spin current $j_{\mathrm{s}}=\ds_{xx}E_x$ builds up spin density $\delta s_z$ (red positive, blue negative), whose magnetization $\mathbf{M}$, antiparallel to the electron spin, drives the current $\ii\q\times\mathbf{M}$ along $\pm y$. (c) Normal incidence through a film with surface Hall sheets, and oblique incidence on KV$_2$Se$_2$O(001), with angle of incidence $\theta$, azimuth $\varphi$ of the plane of incidence from [100], N\'eel vector $\nh$, and complex Kerr angles $\Phi_{\mathrm{s}}$ and $\Phi_{\mathrm{p}}$, whose real and imaginary parts are the rotation and the ellipticity. The curved arrow marks rotation about the normal.}
\end{figure*}

In this work we compute the octupolar response of CrSb, RuO$_2$, and KV$_2$Se$_2$O from first principles, including all magnetization currents and bulk-truncated surfaces. We find that without SOC the continuity equation of each spin determines the octupolar response exactly through $\ds$ in any altermagnet, and that orbital currents activated by SOC dominate the visible response. On KV$_2$Se$_2$O(001), the same continuity equation and a fourfold rotation combined with time reversal remove all $\q$-independent and all SOC-free low-order surface terms. There, near 0.8~eV and at $60^\circ$ incidence, the Kerr angles reach 0.8--1.8~$\mu$rad and follow $\cos 2\varphi$ with the azimuth $\varphi$ of the plane of incidence (Figs.~\ref{fig1} and \ref{fig4}). Because $\ds$ in the near infrared is set mainly by the difference of the spin-resolved Drude weights, the measurement also gives the dc spin-splitter ratio $\ds/\sigma$, so octupolar magneto-optics probes a transport property rather than only magnetic order.

\paragraph{Spin conservation fixes the spin--orbit-free octupolar response.}
We write the part of the conductivity at angular frequency $\omega$ that is even in $\q$, odd under time reversal $\mathcal{T}$, and antisymmetric in its indices through an axial vector $\G$, $\sigma^{A}_{ij}(\q,\omega)=\epsilon_{ijk}\Gamma_k(\q,\omega)$, with $\epsilon_{ijk}$ the Levi-Civita symbol. For the N\'eel vector along $\mathbf{c}$ in all three materials the $\q$-independent Hall term is forbidden, so $\G$ starts at order $q^2$. It enters the dielectric tensor as $\delta\varepsilon_{ij}=\ii\epsilon_{ijk}\Gamma_k/(\varepsilon_0\omega)$, with $\varepsilon_0$ the vacuum permittivity, for the time dependence $e^{-\ii\omega t}$. At finite $\q$ the current contains, besides the Bloch-velocity (orbital) current, the magnetization currents $\ii\q\times\mathbf{M}$ of the spin and of the atomic orbital moments, so $\G$ has orbital--orbital, orbital--spin, and orbital--atomic-moment channels.

Without SOC the spin component along the unit vector $\nh$ of the N\'eel vector is conserved, and the Hamiltonian splits into blocks of spin parallel ($\uparrow$) and antiparallel ($\downarrow$) to $\nh$. Each block has spinless time-reversal symmetry, so the orbital--orbital and orbital--atomic-moment channels vanish and only the longitudinal spin enters the orbital--spin channel. Within one block, particle conservation ties the density vertex at small $\q$ to the velocity [End Matter], so each transition contributes as in the conductivity of its spin, times the sign of that spin, plus a static term that cancels in the sum [End Matter]. Summing the transitions gives
\begin{equation}
\G^{(0)}(\q,\omega)=-\frac{\ii\hbar}{2m_e\omega}\left[\q\,(\nh\cdot\ds\cdot\q)-\nh\,(\q\cdot\ds\cdot\q)\right],
\label{eq:identity}
\end{equation}
where $m_e$ is the electron mass, the superscript marks the SOC-free part, $\ds(\omega)$ includes interband and intraband terms, and the spin $g$ factor is 2. Equation~(\ref{eq:identity}) holds at order $q^2$ in linear response for any relaxation that conserves the particle number of each spin. In Fig.~\ref{fig1}(b), the divergence and the curl each bring one power of $q$, and the spin accumulates within a time $1/\omega$. With $q\sim\omega/c$, where $c$ is the speed of light, Eq.~(\ref{eq:identity}) makes the SOC-free octupolar dielectric response equal, up to a geometric factor of order one, to $\ds$ in units of $\varepsilon_0\omega_C=6.87\times10^{9}$~S/m, with $\omega_C=m_ec^2/\hbar$ the Compton angular frequency. Without SOC, Eq.~(\ref{eq:identity}) identifies the Drude-like and Zeeman quantum-geometric terms of \=Oik\'e \textit{et al.}~\cite{Oike2026arXiv} as the intraband and interband parts of $\ds$.

\begin{figure}[t]
\includegraphics[width=\columnwidth]{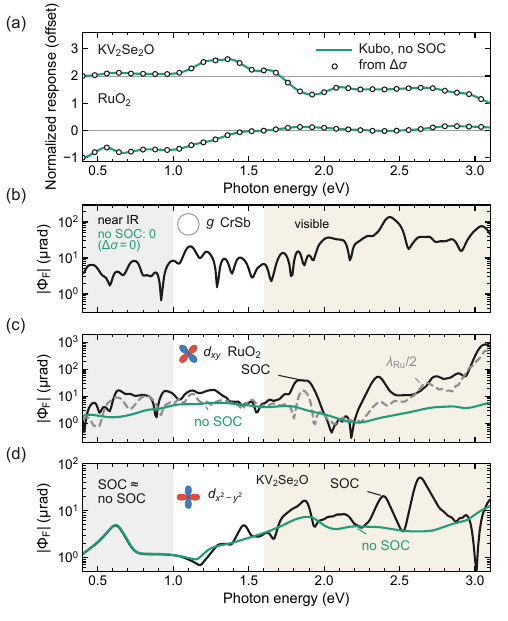}
\caption{\label{fig2}(a) Imaginary part of the spin--orbit-free orbital--spin $\sigma^A_{xy}$ of KV$_2$Se$_2$O ($\q\parallel\hat{\mathbf{x}}+\hat{\mathbf{z}}$, offset by 2) and RuO$_2$ ($\q\parallel\hat{\mathbf{x}}+\hat{\mathbf{y}}$) from the finite-$\q$ Kubo formula (lines) and from Eq.~(\ref{eq:identity}) (circles), each normalized to its maximum modulus. Interband transitions, Lorentzian broadening 0.1~eV. (b)--(d) Modulus of the bulk Faraday angle $\Phi_{\mathrm{F}}$ [End Matter] of 100~nm films with and without SOC, with the broadening $\hbar/\tau$ ($\tau$ the relaxation time) in parentheses: CrSb along $\hat{\mathbf{y}}$ (0.055~eV), RuO$_2$ along $\hat{\mathbf{x}}+\hat{\mathbf{y}}+\hat{\mathbf{z}}$ (0.04~eV; dashed, $\lambda_{\mathrm{Ru}}$ halved), and KV$_2$Se$_2$O along $\hat{\mathbf{x}}+\hat{\mathbf{z}}$ (0.05~eV). Icons show $\ds$ versus the in-plane field direction (red positive, blue negative). Directions are Cartesian, with $x\parallel\mathbf{a}$ and $z\parallel\mathbf{c}$. Shading: near infrared (0.4--1.0~eV) and visible (1.6--3.1~eV).}
\end{figure}

In the $d_{xy}$-wave altermagnet RuO$_2$ only $\ds_{xy}$ is nonzero, and the SOC-free response is the $q_xq_y$ term of $\Gamma_z$. In the $d_{x^2-y^2}$-wave KV$_2$Se$_2$O, $\ds_{xx}=-\ds_{yy}$ and $\Gamma^{(0)}_z=(\ii\hbar/2m_e\omega)(q_x^2-q_y^2)\ds_{xx}$. In the $g$-wave altermagnet CrSb~\cite{Reimers2024NatCommun,Ding2024PRL} the uniform spin-splitter conductivity vanishes by symmetry, and so does the SOC-free octupolar response. For the SOC-free models of KV$_2$Se$_2$O and RuO$_2$, the interband orbital--spin spectra from the finite-$\q$ Kubo formula deviate from Eq.~(\ref{eq:identity}) by 0.04\% and 0.2\% (rms) between 0.4 and 3.1~eV [Fig.~\ref{fig2}(a)].

\paragraph{Spin--orbit-activated orbital currents take over in the visible.}
SOC adds a part that spin conservation does not fix. The atomic coupling $\lambda\mathbf{L}\cdot\mathbf{S}$ between orbital and spin angular momenta contains $\lambda L_zS_z$, with $z$ along $\nh$, which acts on the two spin blocks as opposite orbital Zeeman terms $\pm\lambda L_z/2$. Because the altermagnetic order relates the orbital environments of the two spins by a lattice operation, their orbital Hall-type responses cancel at $\q=0$ but add at order $q^2$. This part is carried by the orbital currents and grows with $\lambda$.

In the Faraday angles of Figs.~\ref{fig2}(b)--\ref{fig2}(d), the response of CrSb comes entirely from SOC. In RuO$_2$ the rms ratio of the SOC-free to the full Faraday angle is 0.27 in the near infrared, 0.45 when $\lambda_{\mathrm{Ru}}$ is halved to 0.104~eV, and 0.02 in the visible. In KV$_2$Se$_2$O, whose SOC is weak, the ratio is 1.02 in the near infrared and 0.38 in the visible. Projected onto the three channels [End Matter], the visible response comes from the orbital--orbital and orbital--atomic-moment channels, with combined weights 0.97, 1.00, and 0.81 in CrSb, RuO$_2$, and KV$_2$Se$_2$O, and the near-infrared response of KV$_2$Se$_2$O from the orbital--spin channel alone. Only the near infrared of the weak-SOC KV$_2$Se$_2$O thus follows Eq.~(\ref{eq:identity}), but these bulk angles are not what transmission measures.

\paragraph{Surface Hall sheets mask the bulk response at normal incidence.}
At normal incidence the bulk rotation is governed by the normal component of $\G(\q)$ with $\q$ along the normal. A $\q$-independent, $\mathcal{T}$-odd Hall sheet conductance at the surface transforms like this component under every operation that keeps the surface, so wherever the bulk allows octupolar Faraday rotation, the surface allows a Hall sheet.

\begin{figure*}[t]
\includegraphics[width=\textwidth]{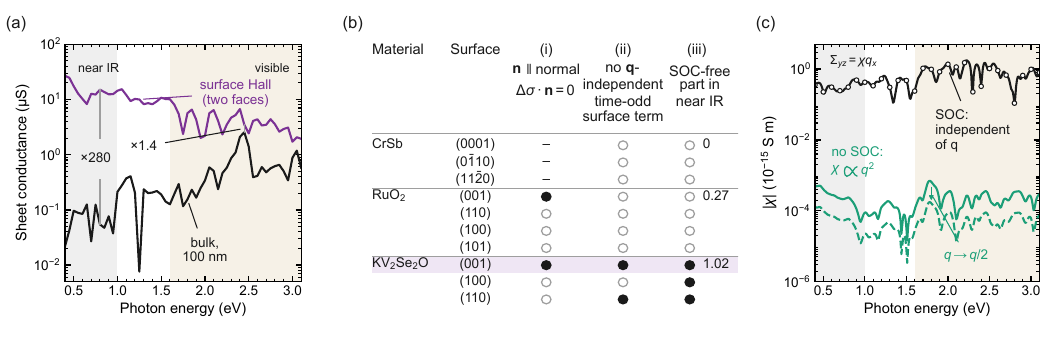}
\caption{\label{fig3}(a) CrSb(0$\bar{1}$10): $\q$-independent Hall sheet conductance of the two faces of an 18-cell slab and bulk octupolar sheet conductance of a 100~nm film, both with $\hbar/\tau=0.05$~eV. (b) The three conditions for a clean readout of $\ds$ on ten surfaces; filled circles mark conditions that are met, dashes mark CrSb, which has no $\ds$, and numbers give the near-infrared rms ratio of the SOC-free to the full Faraday angle (Fig.~\ref{fig2}). (c) KV$_2$Se$_2$O(001): coefficient $\chi\equiv\chi_{yzx}$ of the $\mathcal{T}$-odd surface sheet conductance linear in $q$, $\Sigma_{yz}=\chi q_x$, of a slab of six unit cells with and without SOC, for $q_x=0.005$ (lines) and 0.0025~\AA$^{-1}$ (circles and dashed line).}
\end{figure*}

\begin{figure*}[t]
\includegraphics[width=\textwidth]{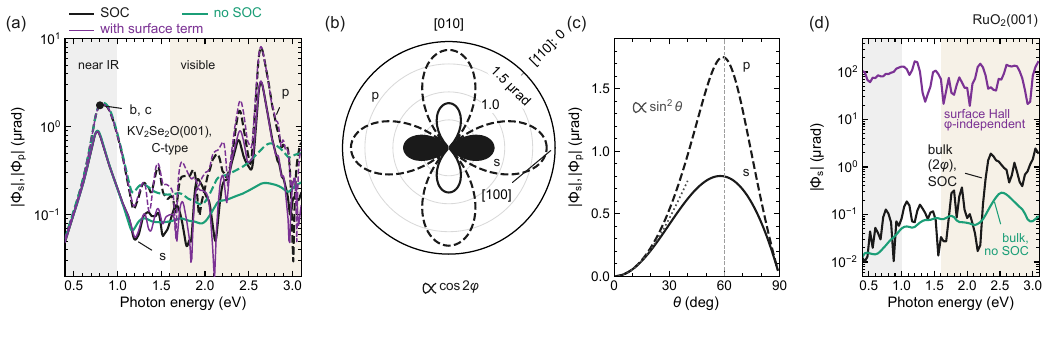}
\caption{\label{fig4}KV$_2$Se$_2$O(001), C-type stacking, $\hbar/\tau=0.05$~eV. (a) Moduli of the Kerr angles, $|\Phi_{\mathrm{s}}|$ (solid) and $|\Phi_{\mathrm{p}}|$ (dashed), at $\theta=60^\circ$ and $\varphi=0$, with SOC, without SOC, and with SOC plus the surface term of a complete Se--V$_2$O--Se termination. The dot marks the working point of (b) and (c). (b) Azimuthal dependence of $|\Phi_{\mathrm{s}}|$ (filled and open lobes for $\mathrm{Re}\,\Phi_{\mathrm{s}}>0$ and $<0$) and $|\Phi_{\mathrm{p}}|$ (dashed) at 0.8~eV and $\theta=60^\circ$. (c) Dependence on the angle of incidence at 0.8~eV; the dotted line is $\propto\sin^2\theta$ and the vertical line marks $60^\circ$. (d) RuO$_2$(001), $\theta=60^\circ$, $\hbar/\tau=0.04$~eV: $\varphi$-independent harmonic of $\Phi_{\mathrm{s}}$ from the Hall sheet of one face and $2\varphi$ harmonic from the bulk, with and without SOC (moduli).}
\end{figure*}

In bulk-truncated slabs [End Matter] of CrSb(0$\bar{1}$10), the geometry of Fig.~\ref{fig2}(b), the Hall sheet conductance of the two faces together is 8--27~$\mu$S in the near infrared and 1.7--10~$\mu$S in the visible [Fig.~\ref{fig3}(a)]. The bulk octupolar sheet conductance of a 100~nm film, the film thickness times $\sigma^A_{zx}$ at the wave vector of the light, is smaller by factors from 1.4 at 2.45~eV to 66--1200 in the near infrared. Faraday rotation of a film thin enough to transmit light is therefore dominated by the surface Hall sheets, and the readout of $\ds$ needs a geometry that forbids them.

\paragraph{Surfaces normal to the N\'eel vector can be clean.}
In reflection at oblique incidence three kinds of surface term enter to first order in $\q$: the normal and in-plane components of a $\q$-independent $\mathcal{T}$-odd axial sheet conductance, and a $\mathcal{T}$-odd symmetric sheet conductance $\Sigma_{ij}=\chi_{ijk}q_k$. The continuity equation behind Eq.~(\ref{eq:identity}) also fixes the spin per unit area that the spin current deposits at a surface with normal $\nus$, proportional to $\nus\cdot\ds\,\mathbf{E}/\omega$. On a face with $\ds\cdot\nus=0$ and $\nh\parallel\nus$, no spin is deposited and the magnetization, parallel to $\nh$, leaves no bound sheet current $\mathbf{M}\times\nus$, so the SOC-free response has no surface term at orders $q^0$ and $q^1$, and Eq.~(\ref{eq:identity}) contains only the in-plane components of $\q$, which the angle of incidence fixes~\cite{Companion}. The $\q$-independent terms of the SOC part vanish, for example, when the surface keeps a fourfold rotation about the normal combined with $\mathcal{T}$, $C_{4z}\mathcal{T}$, which exchanges the sublattices without a translation along the normal.

This gives three conditions for a clean readout of $\ds$: (i) $\nh$ lies along the surface normal and $\ds\cdot\nh=0$; (ii) every $\q$-independent $\mathcal{T}$-odd surface term is forbidden; (iii) SOC is weak enough for the SOC-free part to dominate. Figure~\ref{fig3}(b) applies them to ten surfaces. Only KV$_2$Se$_2$O(001) meets all three, condition (ii) through $C_{4z}\mathcal{T}$, which also survives the half-filled $\sqrt{2}\times\sqrt{2}$ K layer that cleaving leaves on this face~\cite{Gu2026arXiv}. RuO$_2$(001) meets condition (i), but its fourfold screw axis carries a translation of half a lattice period along [001], so the Hall sheet survives on a single face. In the KV$_2$Se$_2$O(001) slab of Fig.~\ref{fig3}(c), $\chi$ changes by at most 11\% when $q_x$ is halved with SOC, whereas without SOC it is $4\times10^{-5}$ to $3.5\times10^{-3}$ of that value and falls fourfold, so the SOC-free $\Sigma_{yz}$ is of order $q_x^3$.

\paragraph{Oblique-incidence Kerr rotation measures the spin-splitter conductivity of KV$_2$Se$_2$O.}
To order $q^2$, symmetry restricts the bulk $\G$ of KV$_2$Se$_2$O to $(-\alpha q_xq_z,\,\alpha q_yq_z,\,\beta(q_x^2-q_y^2))$. The $\beta$ term contains only in-plane components of $\q$. For light incident at angle $\theta$ in a plane at azimuth $\varphi$ from [100] [Fig.~\ref{fig1}(c)], with in-plane wave vector $(\omega/c)\sin\theta\,(\cos\varphi,\sin\varphi)$, Eq.~(\ref{eq:identity}) gives
\begin{equation}
\delta\varepsilon_{xy}=-\frac{1}{2}\,\sin^2\theta\,\cos2\varphi\;\frac{\ds_{xx}(\omega)}{\varepsilon_0\omega_C}.
\label{eq:deps}
\end{equation}
Equation~(\ref{eq:deps}) makes the domain-odd Kerr angles $\Phi_{\mathrm{s}}$ and $\Phi_{\mathrm{p}}$ follow $\cos2\varphi$ [Fig.~\ref{fig4}(b)] and grow as $\sin^2\theta$ at small $\theta$ [Fig.~\ref{fig4}(c)]. At $\theta=60^\circ$ and 0.8~eV their moduli are 0.80 and 1.75~$\mu$rad, with rotations of 0.76 and 0.36~$\mu$rad [Fig.~\ref{fig4}(a)]. They peak near this energy, where the reflectance drops at the screened plasma edge [End Matter]. In the near infrared the SOC-free model reproduces them within 6\%, the SOC-induced $\alpha$ term contributes less than 3\%, and the surface term of a complete Se--V$_2$O--Se termination less than 1\%. Apart from the $\alpha$ term, $\Phi_{\mathrm{s,p}}=f_{\mathrm{s,p}}\,\delta\varepsilon_{xy}$ to first order, with factors $f_{\mathrm{s,p}}$ set by the diagonal dielectric functions, so rotation and ellipticity together with ellipsometry give the complex $\ds_{xx}(\omega)$. In the near infrared the SOC-free response is 94--98\% intraband, so $\ds_{xx}\simeq \ii\Delta D_{xx}/(\omega+\ii/\tau)$, with $\Delta D_{xx}$ the difference of the spin-resolved Drude weights. Divided by the Drude weight $D_{xx}$ from ellipsometry, it gives the dc spin-splitter ratio $\ds_{xx}/\sigma_{xx}$ for a spin-independent relaxation time, 0.80 in our model [End Matter]. Sagnac interferometers, which detect only nonreciprocal rotations, have resolved a few hundred nanoradians at oblique incidence~\cite{Dodge1996JAP} and 0.1~$\mu$rad$/\sqrt{\mathrm{Hz}}$ in the polar geometry~\cite{Xia2006APL}.

RuO$_2$(001), which fails conditions (ii) and (iii), shows what the conditions protect against [Fig.~\ref{fig4}(d)]. Its $\varphi$-independent Hall sheet exceeds the bulk $2\varphi$ term in $\Phi_{\mathrm{s}}$ by a factor of at least 20, and the bulk term contains a comparable SOC-induced part that depends on the termination.

The Kerr signal also tests the debated stacking of KV$_2$Se$_2$O. Our model has the C-type stacking~\cite{Jiang2025NatPhys}, with the same N\'eel vector in all V$_2$O layers. In the G-type stacking reported by neutron diffraction~\cite{Sun2025PRB}, adjacent layers have opposite N\'eel vectors, so the bulk $\ds$ and octupolar response vanish and the signal at 0.8~eV falls below 0.5\% of the C-type value [End Matter]. Spin-polarized scanning tunneling microscopy identified both stackings on cleaved surfaces~\cite{Gu2026arXiv}, and a spatially resolved Kerr measurement should find the near-infrared signal only in C-type regions.

\paragraph{Conclusion.}
Spin conservation ties the SOC-free octupolar magneto-optical response of an altermagnet to its spin-splitter conductivity, in the bulk and at faces normal to the N\'eel vector that receive no spin. Because SOC-activated orbital currents dominate the visible and surface Hall sheets dominate transmission, the readout requires weak SOC, a face normal to the N\'eel vector that collects no spin and forbids $\q$-independent surface terms, and near-infrared light. Octupolar magneto-optics thereby measures the spin-splitter conductivity at optical frequencies and, through its Drude part, the dc spin-splitter ratio. For C-type KV$_2$Se$_2$O, the measurement is the near-infrared Kerr angle of a (001) face at oblique incidence, with the sample rotated about its normal.

A companion paper gives the full formalism, all spectra, the surface analysis, and the convergence of the calculations~\cite{Companion}.

\begin{acknowledgments}
This work was supported by the Natural Science Foundation of Shandong Province (Grant No.~ZR2023QA106), the Overseas Visiting Scholar Program of Jining Medical University, and the Faculty Domestic Visiting Program of Jining Medical University. S.V.C. acknowledges support from the MacDiarmid Institute for Advanced Materials and Nanotechnology. The calculations were performed on the R\=apoi cluster of Victoria University of Wellington.
\end{acknowledgments}

\section*{Data availability}
The data that support the findings of this article are available from the authors upon reasonable request.

\bibliography{references}

\section*{End Matter}

\paragraph{Electronic structure.}
Density functional calculations used Quantum ESPRESSO~\cite{Giannozzi2017JPCM} with the PBE functional~\cite{Perdew1996PRL}, fully relativistic PseudoDojo pseudopotentials~\cite{vanSetten2018CPC}, and SOC, with the N\'eel vector along $\mathbf{c}$, as reported for KV$_2$Se$_2$O~\cite{Gu2026arXiv}. CrSb (NiAs structure, lattice constants 4.103 and 5.463~\AA) and KV$_2$Se$_2$O ($P4/mmm$, 3.9698 and 7.3369~\AA, C-type order, relaxed Se height) were computed without $U$. RuO$_2$ (rutile, 4.4919 and 3.1066~\AA) was computed with Hubbard $U=2.5$~eV and Hund's $J=0.5$~eV on Ru $4d$, which gives $\pm0.54~\mu_B$ on Ru. The V moment of KV$_2$Se$_2$O is $\pm1.42~\mu_B$. Spinor Wannier functions~\cite{Pizzi2020JPCM}, with their numbers in parentheses, were built from Cr $s,d$ and Sb $p$ (36), Ru $d$ and O $p$ (44), and V $d$, Se $p$, and O $p$ (38) orbitals, with frozen windows extending 3--3.5~eV above the Fermi level. The Hamiltonian and the position matrix were symmetrized together under the magnetic space group and split into parts even and odd in the N\'eel vector. The SOC-free models were built from collinear calculations of each spin. For the $\lambda_{\mathrm{Ru}}$-halved spectrum of Fig.~\ref{fig2}(c), atomic $\lambda\,\mathbf{L}\cdot\mathbf{S}$ terms were added to the SOC-free model, with $\lambda$ fitted to the on-site blocks of the SOC model (Ru $4d$: 0.208~eV). All other results with SOC used the spinor models.

\paragraph{Finite-$\q$ response.}
The Kubo conductivity was evaluated at $\pm\q$ with $|\q|=0.005$~\AA$^{-1}$, with density and current vertices that include the Wannier position matrix, so that the vertices are covariant at finite $\q$. The current vertex contains the orbital current and the magnetization currents $\ii\q\times\mathbf{M}$ of the spin and of the atomic orbital moments, and the $\q$-even antisymmetric part was taken from the $\pm\q$ results. Terms with two magnetization currents start at fourth order in $q$, because the time-odd antisymmetric part of the underlying magnetization correlation at $\q=0$ transforms like a net moment, which the magnetic point groups forbid, and the crystals are centrosymmetric. Within one spin block the interband density vertex is $\langle a|e^{-\ii\q\cdot\mathbf{r}}|b\rangle\simeq-\q\cdot\mathbf{v}_{ab}/\omega_{ab}$, for band states $a\neq b$ with energies $E_a-E_b=\hbar\omega_{ab}$, the position operator $\mathbf{r}$ and the velocity matrix element $\mathbf{v}_{ab}$. Partial fractions of the product of the density-vertex and Kubo denominators split each transition into its contribution to the conductivity of its spin and a static term, both divided by $\hbar\omega+\ii\hbar/\tau$. In the sum, the symmetric static parts cancel between $a\to b$ and $b\to a$, and the antisymmetric ones form the anomalous Hall conductivity of the block, which spinless time reversal forbids. The meshes were $96\times96\times72$ for CrSb, $96\times96\times139$ ($\q\parallel\hat{\mathbf{x}}+\hat{\mathbf{y}}$) and $72\times72\times104$ ($\q\parallel\hat{\mathbf{x}}+\hat{\mathbf{z}}$, and both directions for halved $\lambda_{\mathrm{Ru}}$) for RuO$_2$, and $108\times108\times56$ for KV$_2$Se$_2$O, at 300~K. The bulk curve of Fig.~\ref{fig3}(a) used $72\times72\times54$ at 1200~K and the broadening of the slabs. The Lorentzian broadening $\hbar/\tau$ was set by the room-temperature resistivity for CrSb (0.055~eV) and RuO$_2$ (0.04~eV) and taken as 0.05~eV for KV$_2$Se$_2$O. With $\sigma_\uparrow$ and $\sigma_\downarrow$ computed directly from the two spin blocks on these meshes, the SOC-free Kubo response with its intraband terms follows Eq.~(\ref{eq:identity}) to 0.04\% (KV$_2$Se$_2$O) and 0.09\% (RuO$_2$) at $\hbar/\tau=0.05$~eV once $1/\omega$ is read as $1/(\omega+\ii/\tau)$ for all transitions. A constant broadening does not conserve particle number. A conserving relaxation~\cite{Mermin1970PRB} restores the $1/\omega$ and so multiplies the SOC-free response by $(\omega+\ii/\tau)/\omega$, which at 0.8~eV changes the phase of the complex Kerr angles of KV$_2$Se$_2$O by $3.6^\circ$ and their modulus by 0.2\%. Through Eq.~(\ref{eq:identity}), the SOC-free orbital--spin part of KV$_2$Se$_2$O gives $\Delta D_{xx}/D_{xx}=0.79$, and the spin-resolved Drude weights computed directly on a $72\times72\times20$ mesh at 600~K give 0.80. The channel weights are the projections $\sum\mathrm{Re}(\Phi_\kappa\Phi_{\mathrm{F}}^{*})/\sum|\Phi_{\mathrm{F}}|^2$ over an energy range, where $\Phi_\kappa$ is the Faraday angle of channel $\kappa$ alone; they add up to one and can be negative.

\paragraph{Slabs and optics.}
Surface terms were computed for slabs cut from the bulk Wannier models, with in-plane meshes of $32\times24$ for CrSb(0$\bar{1}$10) and $24\times24$ for the (001) faces of RuO$_2$ and KV$_2$Se$_2$O, Fermi smearing at 1200~K, and the Lorentzian broadenings given in Figs.~\ref{fig3} and \ref{fig4}. The $\q$-independent Hall sheet is the antisymmetric part of the slab conductance. The $\q$-linear term follows from slab calculations at $\pm\q$ in the plane, with the current resolved into the two halves of the slab. For KV$_2$Se$_2$O(001) it was computed for slabs of whole unit cells [Fig.~\ref{fig3}(c)] and, for Fig.~\ref{fig4}(a), for slabs terminated by complete Se--V$_2$O--Se layers. The Faraday angle $\Phi_{\mathrm{F}}$ is the domain-odd amplitude converted from the ordinary into the extraordinary propagation mode of the uniaxial medium after propagation through the film, relative to the incident amplitude, to first order in $\delta\varepsilon$ and without interface reflections. The Kerr angles of the semi-infinite crystal, $\Phi_{\mathrm{s}}=r_{\mathrm{ps}}/r_{\mathrm{ss}}$ and $\Phi_{\mathrm{p}}=r_{\mathrm{sp}}/r_{\mathrm{pp}}$, with the first index of $r$ for the reflected and the second for the incident polarization, were obtained with the $4\times4$ transfer-matrix method~\cite{Berreman1972JOSA}, the domain-odd part being $[\Phi(+\G)-\Phi(-\G)]/2$. Surface terms were included as a layer of one lattice constant on top of the bulk. The $q_z$ that enters the $\alpha$ term was taken as the mean of the normal wave vectors of the two refracted modes~\cite{Agranovich1984}.

\paragraph{Measurement.}
For KV$_2$Se$_2$O(001) at 0.8~eV and $\theta=60^\circ$, $\varepsilon_\perp=\varepsilon_{xx}=1.34+2.08\ii$, $\varepsilon_{zz}=5.53+0.40\ii$, and the reflectances are $R_{\mathrm{ss}}=0.35$ and $R_{\mathrm{pp}}=0.07$, near their minima at 0.83 and 0.93~eV. Changing $\varepsilon_{zz}$ by 20\% changes the Kerr angles by less than 1.5\%, changing $\varepsilon_\perp$ by 5\% changes them by up to 7.4\%, and doubling $\hbar/\tau$ to 0.1~eV roughly halves them. For G-type stacking, the alternating layers leave $|\tan(q_z\ell)|=0.4\%$ of the C-type signal, with $q_z$ the normal wave vector of the ordinary mode in the crystal and $\ell$ the layer spacing. The magnetic point group $4'/mm'm$ allows piezomagnetism $M_z\propto u_{xx}-u_{yy}$, with $u_{ij}$ the strain, so field cooling under uniaxial strain along [100] can select one altermagnetic domain.

\end{document}